\documentclass[12pt]{article}
\usepackage{amsmath,amsthm,booktabs,array,longtable,enumitem,microtype,needspace}
\usepackage[T1]{fontenc}
\usepackage[utf8]{inputenc}
\usepackage{lmodern,amssymb}
\usepackage[a4paper,margin=23mm]{geometry}
\usepackage{xcolor,slashed}
\usepackage[colorlinks=true,linkcolor=blue!50!black,citecolor=blue!50!black,urlcolor=blue!50!black,
  bookmarksopen=true,pdfstartview=FitH,
  pdftitle={The Standard Model from the exceptional Jordan algebra}]{hyperref}
\setlist{itemsep=3pt,topsep=2pt}

\newtheorem{theorem}{Theorem}
\newtheorem{proposition}[theorem]{Proposition}
\newtheorem{lemma}[theorem]{Lemma}
\newtheorem{corollary}[theorem]{Corollary}
\theoremstyle{definition}
\newtheorem{definition}[theorem]{Definition}
\newtheorem{remark}[theorem]{Remark}
\newcommand{\SU}{\mathrm{SU}}\newcommand{\U}{\mathrm{U}}
\newcommand{\CC}{\mathbb{C}}\newcommand{\OO}{\mathbb{O}}\newcommand{\ZZ}{\mathbb{Z}}\newcommand{\RR}{\mathbb{R}}
\newcommand{\J}{\mathcal{J}}\newcommand{\g}{\mathfrak{g}}
\newcommand{\su}{\mathfrak{su}}\newcommand{\uu}{\mathfrak{u}}
\newcommand{\tb}{\bar 3}
\newcommand{\Ht}{\widetilde H}
\DeclareMathOperator{\Tr}{Tr}
\newcommand{\Spin}{\mathrm{Spin}}
\newcolumntype{L}[1]{>{\raggedright\arraybackslash}p{#1}}

\title{The Standard Model from the exceptional Jordan algebra}
\author{Albert Schwarz}
\begin{document}
\maketitle
\begin{abstract}
The present paper shows the way to get the Standard Model from the exceptional Jordan algebra (Albert algebra) as the minimal renormalizable quantization of classical CFT related to Albert algebra. We start with description of the embeddings of $\SU(3)\times\U(2)$ (of the gauge group of the Standard Model) into the structure group of the Albert algebra. We show that for every embedding of this kind one can construct a classical four-dimensional CFT as a gauge theory with the group $\SU(3)\times\U(2)$.
At the end of the paper, we show how one can use embeddings of $\SU(3)\times \U(2)$ into the structure group of the Albert algebra to obtain ten-dimensional conformal theories. Four-dimensional CFTs can be obtained from ten-dimensional ones by means of dimensional reduction.
\end{abstract}
\section{Introduction}

The present paper shows the way to get the Standard Model from the exceptional Jordan algebra (Albert algebra) as the minimal renormalizable quantization of classical CFT related to Albert algebra. We start with description of the embeddings of $\SU(3)\times\U(2)$ (of the gauge group of the Standard Model) into the structure group of the Albert algebra. We show that for every embedding of this kind one can construct a classical four-dimensional CFT as a gauge theory with the group $\SU(3)\times\U(2)$. We consider minimal renormalizable quantizations of these CFT's and show that among them one can find the Standard Model and a modification of this model with massive neutrinos. These theories depend on parameters. We explain how the parameters appear in the choice of the embedding, in the choice of the subspaces where the fields take values, in the Yukawa couplings and the potential, in the action of the gauge field and in quantization, and we count them in one example. The CFT leading to the Standard Model and its quantization are considered in detail in a separate paper \cite{II}; that paper does not use the notion of Jordan algebra and can be read independently of the present one.

At the end of the paper, we show how one can use embeddings of $\SU(3)\times \U(2)$ into the structure group of the Albert algebra to obtain ten-dimensional conformal theories. Four-dimensional CFTs can be obtained from ten-dimensional ones by means of dimensional reduction.

\section{The Albert algebra and its structure group}\label{sec:albert}

\subsection{Definitions}

The Albert algebra $H_3(\OO)$ consists of Hermitian $3\times3$ matrices over the octonions with the product $x\circ y=\frac12(xy+yx)$. We work with its complexification $\J=H_3(\OO)\otimes\CC$, which has dimension $27$. It carries a cubic form $N$, the determinant. The \emph{structure group}
$\mathrm{Str}(\J)$ consists of the linear maps $g$ with $N(gx)=\chi(g)N(x)$ for a constant $\chi(g)$. Up to a finite quotient it is $E_6(\CC)\times\CC^\times$, where $\CC^\times$ acts by scaling. A compact subgroup is conjugate into the maximal compact subgroup, which is $E_6\times\U(1)$ up to a finite quotient. The automorphisms of the real algebra
$H_3(\OO)$ form the compact group $F_4\subset E_6$.

\subsection{Matrix model}

We shall not need octonions. Write $\J=\{(X,Y,Z)\}$ with three complex $3\times3$ matrices. Then
\begin{equation}\label{cubic}
N=\det X+\det Y+\det Z-\Tr(XYZ).
\end{equation}
The triples $(a,b,c)\in\SU(3)^3$ act by $(aXb^{-1},\,bYc^{-1},\,cZa^{-1})$ and preserve $N$. This gives the subgroup $\SU(3)^3/\ZZ_3\subset E_6$.

\subsection{What is meant by an embedding}\label{sec:conv}

Let $G=\SU(3)\times\U(2)$. The first factor is color. We write elements of $\U(2)$ as $zV$ with $z\in\U(1)$ and $V\in\SU(2)$. Then
\[
G=\big(\SU(3)\times\SU(2)\times\U(1)\big)/\ZZ_2 .
\]
$(m,n)_q$ denotes the representation of dimension $m$ under $\SU(3)$ and $n$ under $\SU(2)$ in which $z$ acts by $z^q$. It is a representation of $G$ if and only if
\begin{equation}\label{parity}
q\in\ZZ,\qquad q\equiv n-1\pmod 2 .
\end{equation}

\begin{definition}\label{def:emb}
An \emph{embedding} of $G$ in the structure group is a continuous homomorphism $\iota:G\to\mathrm{Str}(\J)$ with finite kernel.
\end{definition}

A finite kernel must be allowed. On the fields of the Standard Model a subgroup $\ZZ_3\subset G$ acts trivially, and the group acting faithfully is $G/\ZZ_3=S(\U(3)\times\U(2))$. We identify embeddings that differ by conjugation, by the outer automorphism of $E_6$ (which exchanges $\J$ and $\J^*$), or by complex conjugation in a factor of $G$.

\section{The embeddings}\label{sec:list}

We take the entries of the triple $(a,b,c)$ from the following list. Here $U\in\SU(3)$ is color.
\begin{itemize}
\item $U$ or $\bar U$: color in the defining representation or its conjugate.
\item $W_n=\operatorname{diag}(z^{-n}V,\,z^{2n})$: a weak doublet and a singlet.
\item $T_b=\operatorname{diag}(z^{b_1},z^{b_2},z^{b_3})$ with $b_1+b_2+b_3=0$: no color or weak action.
\item $S^2V$: the weak group acting irreducibly in dimension $3$.
\end{itemize}

\begin{theorem}\label{thm:list}
Up to the identifications above, every embedding of $G$ belongs to one of the following eleven classes.

\textup{(a)} Seven families in which $z$ can act through $E_6$:
\begin{center}
\normalfont\small
\setlength{\tabcolsep}{5pt}
\begin{tabular}{@{}clL{0.53\textwidth}L{0.17\textwidth}@{}}
\toprule
Family & Triple & Decomposition of $\J$ & Integers, $s=0$\\
\midrule
1 & $(U,W_n,T_b)$ & $(3,2)_n+(3,1)_{-2n}+\sum_i\big[(\tb,1)_{b_i}+(1,2)_{-n-b_i}+(1,1)_{2n-b_i}\big]$ & $n$ odd, $b_i$ even\\
2 & $(U,W_n,W_m)$ & $(3,2)_n+(3,1)_{-2n}+(\tb,2)_{-m}+(\tb,1)_{2m}+(1,3)_{m-n}+(1,1)_{m-n}+(1,2)_{-n-2m}+(1,2)_{2n+m}+(1,1)_{2n-2m}$ & $n$, $m$ odd\\
3 & $(U,S^2V,T_b)$ & $(3,3)_0+\sum_i\big[(\tb,1)_{b_i}+(1,3)_{-b_i}\big]$ & $b_i$ even, not all $0$\\
4 & $(U,U,W_n)$ & $(8,1)_0+(1,1)_0+(3,2)_n+(3,1)_{-2n}+(\tb,2)_{-n}+(\tb,1)_{2n}$ & $n$ odd\\
5 & $(U,\bar U,W_n)$ & $(6,1)_0+(\tb,1)_0+(\tb,2)_n+(\tb,2)_{-n}+(\tb,1)_{2n}+(\tb,1)_{-2n}$ & $n$ odd\\
6 & $(U,S^2V,W_n)$ & $(3,3)_0+(1,4)_n+(1,2)_n+(1,3)_{-2n}+(\tb,2)_{-n}+(\tb,1)_{2n}$ & $n$ odd\\
7 & $\SU(6)\times\SU(2)$ & $(\bar6,1)_0+(3,3)_0+(3,2)_n+(3,2)_{-n}$ & $n$ odd\\
\bottomrule
\end{tabular}
\end{center}

\textup{(b)} Four classes in which $z$ acts by the scalar $z^s$, with $s\ne0$ even:
\begin{center}
\normalfont\small
\begin{tabular}{@{}cll@{}}
\toprule
Class & Realization & Decomposition of $\J$\\
\midrule
8 & $(U,S^2V,S^2V)$ & $(3,3)_s+(\tb,3)_s+(1,5)_s+(1,3)_s+(1,1)_s$\\
9 & $(U,U,S^2V)$ & $(8,1)_s+(1,1)_s+(3,3)_s+(\tb,3)_s$\\
10 & $(U,\bar U,S^2V)$ & $(6,1)_s+(\tb,1)_s+2(\tb,3)_s$\\
11 & $\SU(3)\times G_2$, $\SU(2)$ principal in $G_2$ & $(\bar6,1)_s+(3,7)_s$\\
\bottomrule
\end{tabular}
\end{center}

\textup{(c)} In \textup{(a)} the action may also be multiplied by a scalar $z^s$. This adds $s$ to all charges. The numbers $n,m,b_i,s$ are then rational, and the only condition is \eqref{parity} for all components of $\J$. Explicitly, this condition is the following.
\begin{center}
\normalfont\small
\begin{tabular}{@{}cL{0.8\textwidth}@{}}
\toprule
Family & Condition\\
\midrule
1 & $n+s$ is an odd integer and $b_i+s$ are even integers; then $3s$ is an even integer\\
2 & $n+s$ and $-m+s$ are odd integers and $3s$ is an even integer\\
3--7 & $s$ is an even integer, and the conditions of the last column of the table in \textup{(a)} hold; in family 3 the case $b=0$ is allowed if $s\ne0$\\
\bottomrule
\end{tabular}
\end{center}
\end{theorem}

\begin{proof}
We first classify embeddings of $\su(3)\oplus\su(2)$ in $\mathfrak e_6$ and then add the abelian factor.

\emph{Step 1: color.} Color commutes with $\su(2)$, so it lies in a proper Levi subalgebra of $\mathfrak e_6$. Take a minimal one. In a factor $A_r$ color then acts irreducibly on $\CC^{r+1}$. In a factor $D_r$ the vector representation is a sum of distinct irreducible orthogonal representations. The irreducible representations of $\su(3)$ of dimension at most $10$ have dimensions $1,3,6,8,10$, and only the $1$ and the $8$ are orthogonal. The possible Levi subalgebras are therefore
\[
A_2;\quad 2A_2\ \text{(parallel or opposite orientation)};\quad A_5\ (\CC^6=S^2\CC^3);\quad D_4\ (\CC^8=\text{adjoint}).
\]
\emph{Step 2: the centralizer of color.} From the branchings of the adjoint representation under $\SU(3)^3$ and $\SU(6)\times\SU(2)$, the centralizers are, in this order,
\[
2A_2;\qquad A_2,\ \ G_2;\qquad A_1;\qquad 2\,\uu(1).
\]
\emph{Step 3: weak isospin.} The image of $\su(2)$ is a nonzero $\su(2)$ in the centralizer. By the Jacobson--Morozov theorem the classes correspond to nonzero nilpotent orbits.
\begin{itemize}
\item In $2A_2$ each factor contains a trivial, minimal or principal $\su(2)$. Up to exchange of the factors this gives the classes 1, 2, 3, 6 and 8.
\item In $A_2$ there are two: 4 and 9.
\item In $G_2$ there are four. The $7$ restricts to $2+2+1+1+1$, $3+2+2$, $3+3+1$ or $7$. These are the classes 5, 7, 10 and 11.
\item In $A_1$ there is one, with $\J=(15,1)+(\bar6,2)$. In $2\,\uu(1)$ there is none.
\end{itemize}
\emph{Step 4: the abelian factor.} It commutes with $\su(3)\oplus\su(2)$. In the classes 1--7 the centralizer in $\mathfrak e_6$ has rank $3,2,2,1,1,1,1$, and its Cartan subalgebra gives the charges in the table, up to the Weyl group. In the other classes the centralizer is zero, and only scaling remains.

\emph{Step 5: the group.} The structure group acts faithfully on $\J$. So a homomorphism of Lie algebras lifts to $G$ if and only if \eqref{parity} holds on $\J$. For $s=0$ this gives the last column. For $s\ne0$ it gives the conditions in (c). In family 1 the conditions for $(3,2)_{n+s}$ and $(\tb,1)_{b_i+s}$ imply the conditions for the other components, because $3s=\sum_i(b_i+s)$. In family 2 the same is true for the conditions for $(3,2)_{n+s}$, $(\tb,2)_{-m+s}$ and $(3,1)_{-2n+s}$. In the families 3--7 there is a component with the charge $s$ and an odd weak dimension, so $s$ is even. In the classes 8--11 all weak dimensions are odd, so $s$ must be even. The last class, $(15,1)_s+(\bar6,2)_s$, would need $s$ both even and odd, so it is excluded. The kernel is finite if and only if the abelian factor acts nontrivially.
\end{proof}

\begin{remark}
The condition \eqref{parity} matters only for the class $(15,1)+(\bar6,2)$ of Step 3 and for the allowed values of the charges. For the Lie algebra $\su(3)\oplus\su(2)\oplus\uu(1)$ there are twelve classes, with arbitrary real charges: a homomorphism of Lie algebras does not restrict them. The charges are commensurable if the image of the abelian factor is a closed circle, and they are integers that obey \eqref{parity} if the homomorphism lifts to $G$. In (c) the numbers $n,m,b_i,s$ can be fractional; only the charges of the components of $\J$, which are their combinations, must be integers.
\end{remark}

\begin{remark}
The embeddings that preserve a real form $H_3(\OO)\subset\J$ are those of family 2 with $n=m$ and of family 4, both with $s=0$. These are the embeddings in $F_4$. The first is that of Todorov and Dubois-Violette \cite{TDV,DVT}.
\end{remark}

\section{The conformal field theory of an embedding}\label{sec:cft}

\subsection{The action}

An embedding determines the gauge fields and their action on $\J$. We must also say which components are fermions and which are scalars.

\begin{definition}\label{def:cft}
Let $\iota$ be an embedding. Let $F\subset\J$ be a $G$-invariant complex subspace and $S\subset\J$ a $G$-invariant \emph{real} subspace. The theory $T(\iota;F,S)$ has gauge group $G$, a left-handed Weyl fermion $\psi$ with values in $F$, a scalar $\phi$ with values in $S$, and the action
\begin{equation}\label{action}
S_0=\int d^4x\Big[-\sum_{i}\frac{1}{4g_i^2}F_i^2+i\bar\psi\bar\sigma^\mu D_\mu\psi+\tfrac12|D\phi|^2
-\big(\mathcal Y(\psi,\psi,\phi)+\mathrm{h.c.}\big)-V_4(\phi)\Big].
\end{equation}
Here $V_4$ is an invariant quartic form. $\mathcal Y$ is a linear combination of the $G$-invariant components of the polarized cubic form $N(\psi,\psi,\phi)$, with an independent coefficient for each component. In the \emph{full} theory $F=S=\J$.
\end{definition}

The two spinors in the Yukawa term are contracted antisymmetrically and anticommute. So a form that is symmetric in the internal indices, such as $N$, is what is needed. The space $S$ is real because one physical doublet can occupy two conjugate components of $\J$. For $r$ generations replace $F$ by $F\otimes\CC^r$ and the coefficients by $r\times r$ matrices.

\begin{theorem}\label{thm:cft}
For every embedding $\iota$ and every choice of $F$ and $S$, the theory $T(\iota;F,S)$ is a classical conformal field theory in four dimensions with gauge group $\SU(3)\times\U(2)$.
\end{theorem}
\begin{proof}
Put the theory on a space with metric $g$ and add the term $\frac1{12}R|\phi|^2$, with the sign for which the scalar operator is the conformal Laplacian. Under $g\to e^{2\sigma}g$ let the connection be fixed, $\phi\to e^{-\sigma}\phi$ and $\psi\to e^{-3\sigma/2}\psi$. Then the gauge term, the spinor term, the Yukawa term and the potential in \eqref{action} acquire the factor $e^{-4\sigma}$, which cancels the factor of the volume element; for the spinor term this is the covariance of the Dirac operator. The scalar term $\frac12|D\phi|^2+\frac1{12}R|\phi|^2$ acquires this factor up to a total derivative; this is the covariance of the conformal Laplacian. So the action is invariant. A conformal transformation of flat space is a diffeomorphism followed by such a rescaling that restores the metric.
\end{proof}

\subsection{The Yukawa couplings}

The factor $z^s$ multiplies $N$ by $z^{3s}$. So the cubic form gives gauge-invariant couplings if and only if $s=0$. In that case every component of $N$ is invariant. All nonzero components are listed here, up to coefficients.
\begin{center}
\small
\setlength{\tabcolsep}{5pt}
\begin{longtable}{@{}cL{0.44\textwidth}L{0.44\textwidth}@{}}
\toprule
Family & Names of the components & Cubic couplings\\
\midrule\endhead
1 & $q=(3,2)_n$, $p=(3,1)_{-2n}$, $r_i=(\tb,1)_{b_i}$, $\ell_i=(1,2)_{-n-b_i}$, $\sigma_i=(1,1)_{2n-b_i}$ &
 $q\,\ell_i r_i$, \ $p\,\sigma_i r_i$, \ $\ell_i\ell_j\sigma_k$ ($i,j,k$ distinct), \ $qqp$, \ $r_1r_2r_3$\\
2 & $q=(3,2)_n$, $p=(3,1)_{-2n}$, $q'=(\tb,2)_{-m}$, $r=(\tb,1)_{2m}$, $\tau=(1,3)_{m-n}$, $\sigma_0=(1,1)_{m-n}$, $\ell=(1,2)_{-n-2m}$, $\ell'=(1,2)_{2n+m}$, $\sigma=(1,1)_{2n-2m}$ &
 $q\,\ell r$, \ $p\,\ell' q'$, \ $\sigma_0\ell\ell'$, \ $\tau\ell\ell'$, \ $p\,\sigma r$, \ $q\tau q'$, \ $q\sigma_0q'$, \ $\sigma\tau\tau$, \ $\sigma\sigma_0\sigma_0$, \ $qqp$, \ $q'q'r$\\
3 & $q=(3,3)_0$, $r_i=(\tb,1)_{b_i}$, $t_i=(1,3)_{-b_i}$ & $q\,t_ir_i$, \ $qqq$, \ $t_1t_2t_3$, \ $r_1r_2r_3$\\
4 & $a=(8,1)_0$, $c=(1,1)_0$, $q=(3,2)_n$, $p=(3,1)_{-2n}$, $q'=(\tb,2)_{-n}$, $r=(\tb,1)_{2n}$ &
 $aqq'$, \ $apr$, \ $cqq'$, \ $cpr$, \ $aaa$, \ $aac$, \ $ccc$, \ $qqp$, \ $q'q'r$\\
5 & $a=(6,1)_0$, $c=(\tb,1)_0$, $q=(\tb,2)_n$, $p=(\tb,1)_{-2n}$, $q'=(\tb,2)_{-n}$, $r=(\tb,1)_{2n}$ &
 $aqq'$, \ $apr$, \ $cqq'$, \ $cpr$, \ $aaa$, \ $acc$, \ $qqp$, \ $q'q'r$\\
6 & $q=(3,3)_0$, $f=(1,4)_n$, $\ell=(1,2)_n$, $t=(1,3)_{-2n}$, $q'=(\tb,2)_{-n}$, $r=(\tb,1)_{2n}$ &
 $qfq'$, \ $q\ell q'$, \ $qtr$, \ $fft$, \ $f\ell t$, \ $\ell\ell t$, \ $qqq$, \ $q'q'r$\\
7 & $a=(\bar6,1)_0$, $c=(3,3)_0$, $q_\pm=(3,2)_{\pm n}$ & $aq_+q_-$, \ $cq_+q_-$, \ $aaa$, \ $acc$, \ $ccc$\\
\bottomrule
\end{longtable}
\end{center}
For $s\ne0$, and in the classes 8--11, the theory has gauge and quartic couplings only.

\section{Minimal renormalizable quantizations}\label{sec:quant}

\subsection{Definition}

The theory $T(\iota;F,S)$ may have gauge anomalies. Then it cannot be quantized without new fields. We add as few as possible.

\begin{definition}\label{def:min}
A \emph{renormalizable quantization} of $T(\iota;F,S)$ consists of a set $A$ of added left-handed fermions such that all gauge, mixed gravitational and Witten anomalies of $F\oplus A$ cancel, together with all gauge-invariant local terms of dimension at most four in the resulting fields, with arbitrary coefficients. It is \emph{minimal} if no nonzero subrepresentation of $A$ is anomaly-free by itself.
\end{definition}

So no anomaly-free part can be removed from $A$. Scalars are never added, because anomaly cancellation does not require them. The terms of dimension four are added because renormalization generates them in general. The mass terms break the classical conformal invariance.

If $A\ne0$, the added fermions and their kinetic terms are present already in the classical limit. So in this case the classical limit of the quantized theory is not $T(\iota;F,S)$, but the theory with the fermions $F\oplus A$: the construction consists of two steps, an anomaly-free extension and a quantization. In Theorem~\ref{thm:main} below no fermions are added.

Thus a renormalizable quantization is not a single theory but a family of theories. The set $A$ determines the fields and the form of the Lagrangian, and the coefficients of the terms are parameters. Some of them are absent from the classical theory; the coefficients of the mass terms always are. When we say below that a quantization is the Standard Model, we mean this family. The parameters are discussed in Section~\ref{sec:param}.

\begin{proposition}\label{prop:anom}
Let all of $\J$ be left-handed fermions. The perturbative gauge anomalies and the mixed gravitational anomaly cancel if and only if $s=0$.
\end{proposition}
\begin{proof}
For $s=0$ the Lie algebra of $G$ is mapped to $\mathfrak e_6$. On the Lie algebra $\mathfrak e_6$ there are no invariant cubic polynomials and no invariant linear functions. (The cubic form $N$ is a polynomial on $\J$, not on $\mathfrak e_6$.) For $s\ne0$ the mixed gravitational anomaly is the trace of the charge on $\J$, which is $27s$.
\end{proof}

The full theories contain representations that do not occur in the Standard Model. The Standard Model is obtained for smaller $F$ and $S$.

\subsection{The Standard Model}

In terms of $G$ one generation of the Standard Model is
\begin{equation}\label{family}
Q=(3,2)_1,\quad u^c=(\tb,1)_{-4},\quad d^c=(\tb,1)_2,\quad L=(1,2)_{-3},\quad e^c=(1,1)_6 .
\end{equation}
The hypercharge is $Y=q/6$, all fields are left-handed, and $c$ denotes the conjugate of a right-handed field. The right-handed neutrino is $\nu^c=(1,1)_0$. The Higgs doublet is $H=(1,2)_3$, and $\Ht=i\sigma_2\bar H=(1,2)_{-3}$.

\begin{theorem}\label{thm:main}
Let $\iota_0$ be the embedding of family 1 with $s=0$, $n=1$ and $b=(2,2,-4)$, that is
\begin{equation}\label{emb}
a=U,\qquad b=\operatorname{diag}(z^{-1}V,z^2),\qquad c=\operatorname{diag}(z^2,z^2,z^{-4}).
\end{equation}
Identify components of $\J$ with fields as follows, with dots for the components that are not used:
\begin{equation}\label{place}
X=(\,Q\ |\ \cdot\,),\qquad Y=\begin{pmatrix}L&\Ht&H\\ \cdot&\nu^c&e^c\end{pmatrix},\qquad Z=\begin{pmatrix}\cdot\\ d^c\\ u^c\end{pmatrix}.
\end{equation}
\begin{enumerate}
\item Let $F$ consist of $Q,u^c,d^c,L,e^c$ in three copies, and let $S$ be the real space of pairs $(\Ht,H)$. Then in every minimal renormalizable quantization of $T(\iota_0;F,S)$ no fields are added, and the quantized theory is \textbf{the Standard Model}. It has one parameter that is absent from the classical theory, the coefficient $t$ of $H^\dagger H$.
\item If $F$ contains also three copies of $\nu^c$, again no fields are added, and the quantized theory is \textbf{the Standard Model with massive neutrinos}. The parameters that are absent from the classical theory are $t$ and the symmetric matrix $M$ in the term $\nu^cM\nu^c$.
\end{enumerate}
In both cases all Yukawa couplings are components of the cubic form \eqref{cubic}.
\end{theorem}
\begin{proof}
The charges follow from the table in Theorem~\ref{thm:list}. The fermions of one generation are anomaly-free. The singlet $\nu^c$ does not contribute to anomalies. If $F$ is anomaly-free, then so is every admissible $A$, and a minimal $A$ is zero. The four products
\begin{equation}\label{channels}
Qu^cH,\qquad Qd^c\Ht,\qquad Le^c\Ht,\qquad L\nu^cH
\end{equation}
occur in \eqref{cubic}, the first two in $\Tr XYZ$ and the last two in $\det Y$. By \eqref{family} these are the only gauge-invariant couplings of two fermions and the scalar. The other terms of dimension at most four are the gauge and kinetic terms, $(H^\dagger H)^2$, $H^\dagger H$ and, in case 2, $\nu^c\nu^c$. The resulting action is written and studied in \cite{II}.
\end{proof}

\subsection{Other embeddings that lead to the Standard Model}

The Standard Model can also be obtained from other embeddings, if some of its fermions are added in quantization.

\begin{lemma}\label{lem:combo}
Let $a_Q,a_u,a_d,a_L,a_e\ge0$ be integers. The fermions $a_QQ+a_uu^c+a_dd^c+a_LL+a_ee^c$ are anomaly-free if and only if all five integers are equal.
\end{lemma}
\begin{proof}
The conditions from $\su(3)^3$, $\su(3)^2\uu(1)$, $\su(2)^2\uu(1)$ and gravity are
\[
2a_Q=a_u+a_d,\quad a_Q-2a_u+a_d=0,\quad a_Q=a_L,\quad a_Q-2a_u+a_d-a_L+a_e=0 .
\]
The first two give $a_u=a_d=a_Q$, the third gives $a_L=a_Q$, and the last then gives $a_e=a_Q$. Conversely, for one generation also the trace of $q^3$ is $6-192+24-54+216=0$, and the number of weak doublets is four, which is even.
\end{proof}

\begin{proposition}\label{prop:complete}
Let $F$ be a nonempty set of the multiplets \eqref{family}, possibly with $\nu^c$, with at least one charged multiplet, and let $A$ consist of the multiplets of \eqref{family} that are missing in $F$. Then $A$ gives a minimal renormalizable quantization. The same holds for three copies.
\end{proposition}
\begin{proof}
$F\oplus A$ is anomaly-free by Lemma~\ref{lem:combo}. A subrepresentation of $A$, or of three copies of it, has multiplicity zero for each charged multiplet in $F$. If it is anomaly-free, all its multiplicities are equal, hence zero.
\end{proof}

If $F$ is an incomplete generation, the set $A$ in a minimal quantization is not unique. For example, one can add the conjugate of the charged part of $F$ instead. The Standard Model is then one of several minimal quantizations.

To obtain a definite list we impose a condition that connects the Yukawa couplings with the Albert algebra. \textbf{This condition is our choice. It is not needed for Theorem~\ref{thm:main}.}

\begin{theorem}\label{thm:which}
Consider embeddings and spaces $F,S$ such that $F$ consists of multiplets of one generation, possibly with $\nu^c$, that $S$ is one Higgs doublet, and that the cubic form gives \emph{at least one} nonzero Yukawa coupling. These embeddings are the following, all with $s=0$.
\end{theorem}
\begin{center}
\small
\setlength{\tabcolsep}{4pt}
\begin{longtable}{@{}cL{0.25\textwidth}L{0.17\textwidth}L{0.13\textwidth}L{0.14\textwidth}L{0.15\textwidth}@{}}
\toprule
Entry & Embedding & Fermions from $\J$ & Added & Yukawa from the cubic & Result\\
\midrule\endhead
1a & $n=1$, $b=(2,2,-4)$ & $Q,u^c,d^c,L,e^c$, $(\nu^c)$ & none & $u,\ d,\ e,\ \nu$ & SM; with $\nu^c$, SM$_\nu$\\\addlinespace
1b & $n=1$, $b=(2,x,-2-x)$, $x$ even & $Q,d^c,L,(\nu^c)$ & $u^c,e^c$ & $d$ & SM; with $\nu^c$, SM$_\nu$\\\addlinespace
1c & $n=1$, $b=(-4,x,4-x)$, $x$ even & $Q,u^c,e^c$ & $d^c,L$ & $u$ & SM\\\addlinespace
1d & $b=(3-n,3-n,2n-6)$, $n$ odd & $L,e^c$ & $Q,u^c,d^c$ & $e$ & SM\\\addlinespace
1e & $b=(3-n,-3-n,2n)$, $n$ odd & $L,\nu^c$ & $Q,u^c,d^c,e^c$ & $\nu$ & SM$_\nu$\\\addlinespace
2a & $(n,m)=(1,1)$ & $Q,d^c,L,(\nu^c)$ & $u^c,e^c$ & $d,\ \nu$ & SM; with $\nu^c$, SM$_\nu$\\\addlinespace
2c & $(n,m)=(-3,3)$ & $L,e^c$ & $Q,u^c,d^c$ & $e$ & SM\\
\bottomrule
\end{longtable}
\end{center}
SM is the Standard Model with massless neutrinos and SM$_\nu$ the one with massive neutrinos. The third column gives the largest possible $F$: the fermions that are available for all values of the parameter. One can also take a part of them, if at least one Yukawa coupling of the fifth column remains; then the other multiplets of the generation are added. A component of $\J$ can be used twice, for a fermion and for a scalar, as independent fields: in 1b and 2a the multiplets $L$ and $\Ht$ occupy the same component. In 1b--1e the parameter takes only values for which the embedding is not 1a.

\begin{proof}
A nonzero coupling requires $s=0$. It must be one of \eqref{channels}, or a conjugate, which is related to it by the identifications. Each of them contains a colorless weak doublet. Families 3, 4, 5 and 7 have none. In family 6 the only one is $\ell$, and its couplings $q\ell q'$, $f\ell t$, $\ell\ell t$ contain a weak triplet, so none is of the form \eqref{channels}.

\emph{Family 1.} The couplings with a doublet are $q\ell_ir_i$ and $\ell_i\ell_j\sigma_k$.
\begin{itemize}
\item $q\ell_ir_i$ is a quark coupling. It requires $n=1$, and $b_i=-4$ (for $u^c$) or $b_i=2$ (for $d^c$). The charge of $\ell_i$ is then $3$ or $-3$, as needed.
\item $\ell_i\ell_j\sigma_k=Le^c\Ht$ requires $b_i=b_j=3-n$ and $b_k=2n-6$. The charge of $\sigma_k$ is then $6$.
\item $\ell_i\ell_j\sigma_k=L\nu^cH$ requires $-n-b_i=-3$ and $-n-b_j=3$. So $b=(3-n,-3-n,2n)$, and $\sigma_k$ has charge $0$.
\end{itemize}
\emph{Family 2.} The couplings with a doublet and no triplet are $q\ell r$, $p\ell'q'$ and $\sigma_0\ell\ell'$. The first two are exchanged by the outer automorphism of $E_6$.
\begin{itemize}
\item $q\ell r$ requires $n=1$ and $2m=2$ or $-4$. Since $m$ is odd, $m=1$.
\item $\sigma_0\ell\ell'=Le^c\Ht$ requires $n+2m=3$ and $2n+m=-3$. So $(n,m)=(-3,3)$.
\item $\sigma_0\ell\ell'=L\nu^cH$ requires $n=m=\pm1$, which is the first case again.
\end{itemize}
The integers are restricted by the table in Theorem~\ref{thm:list}. The added fermions are those of Proposition~\ref{prop:complete}.
\end{proof}

\begin{proposition}\label{prop:sfam}
Up to the identifications of Section~\ref{sec:conv} and a permutation of $b_1,b_2,b_3$, the embeddings of Theorem~\ref{thm:list} for which $\J$ contains the five multiplets \eqref{family} are the embeddings of family 1 with
\begin{equation}\label{sfam}
n=1-s,\qquad b=(2+2s,\ 2-s,\ -4-s),\qquad 3s\in2\ZZ .
\end{equation}
For all of them $\J$ contains also $\nu^c$. For an embedding \eqref{sfam} the following conditions are equivalent:
\begin{enumerate}
\item $s=0$, that is, the embedding is $\iota_0$ (entry 1a);
\item the cubic form gives a nonzero gauge-invariant Yukawa coupling;
\item the space $\J^G$ of $G$-invariant vectors has dimension two.
\end{enumerate}
\end{proposition}
\begin{proof}
A generation contains a color triplet that is a weak doublet and two weak singlets of the conjugate color type. In the families 2 and 4 there is only one such singlet for each doublet, and in the families 5, 6 and 7 there is none. In family 3 and in the classes 8--11 there are no weak doublets. In family 1 the conditions for $Q$, $d^c$ and $u^c$ are $n+s=1$, $b_2+s=2$ and $b_3+s=-4$, up to a permutation of $b_i$ and up to the complex conjugation in $\U(2)$, which changes the signs of all charges. With $b_1=-b_2-b_3$ this gives \eqref{sfam}. Then the charges of $\ell_i$ are $(-3,\ -3+3s,\ 3+3s)$, and the charges of $\sigma_i$ are $(-3s,\ 0,\ 6)$. So $L=\ell_1$, $\nu^c=\sigma_2$ and $e^c=\sigma_3$, as in \eqref{place}, and by Theorem~\ref{thm:list}(c) the condition \eqref{parity} is $3s\in2\ZZ$. The cubic form is multiplied by $z^{3s}$. So it is invariant only for $s=0$, and in this case it contains the couplings \eqref{channels}. The invariant vectors are the singlets with zero charge. These are $\sigma_2$ and, only for $s=0$, also $\sigma_1$.
\end{proof}

For example, for $s=2$ we obtain $n=-1$ and $b=(6,0,-6)$. Then $\J$ contains a generation, $\nu^c$ and a doublet $(1,2)_3$, and no fermions have to be added. But the cubic form has the charge $6$ and gives no Yukawa couplings. This embedding is not in the list of Theorem~\ref{thm:which}.

\textbf{The embedding 1a is distinguished.} By Proposition~\ref{prop:sfam} it is the only embedding with $s=0$ for which $\J$ contains a complete generation, so that nothing is added. It also has a geometric meaning. The elements of rank one are the nonzero $x\in\J$ with $dN(x)=0$, that is, with
\[
\operatorname{adj}X=YZ,\qquad\operatorname{adj}Y=ZX,\qquad\operatorname{adj}Z=XY .
\]
They form a cone of dimension $17$, on which the group $E_6(\CC)$ acts transitively. The vector $\sigma_1$, the lower left entry of $Y$, is a gauge-invariant element of rank one. A tangent vector $v$ to the cone at $\sigma_1$ obeys the linearized equations: $N(\sigma_1,v,w)=0$ for all $w\in\J$, where $N(\cdot,\cdot,\cdot)$ is the polarized cubic form. Up to a factor, the quadratic form $N(\sigma_1,v,v)$ is
\[
Y_{12}Y_{23}-Y_{13}Y_{22}-\sum_aX_{a3}Z_{1a} .
\]
Its rank is $10$. So the linearized equations determine a space $T$ of dimension $17$, and $T$ is the tangent space. It is given by the equations $X_{a3}=0$, $Z_{1a}=0$ and $Y_{12}=Y_{13}=Y_{22}=Y_{23}=0$. Comparing with \eqref{place}, we see that $T/\CC\sigma_1$ consists exactly of
$Q,u^c,d^c,L,e^c,\nu^c$. (Compare \cite{Boyle}).

The cubic form vanishes on $T$, and $N(\sigma_1,v,w)=0$ for $v\in T$. Hence the polarized cubic form induces a map
\[
\mathrm{Sym}^2\big(T/\CC\sigma_1\big)\otimes\big(\J/T\big)\to\CC .
\]
The space $\J/T$ consists of the doublets $\Ht$, $H$ and of the two color triplets that are not used in \eqref{place}: $p=(3,1)_{-2}$, the third column of $X$, and $r_1=(\tb,1)_2$, the first row of $Z$. The components of this map that contain the doublets are the four Yukawa couplings \eqref{channels}. The components that contain the triplets are $QQp$, $QLr_1$, $d^c\nu^cp$, $u^ce^cp$ and $u^cd^cr_1$. They do not appear in the theory of Theorem~\ref{thm:main}, because $S$ does not contain the triplets.

\section{The parameters}\label{sec:param}

A renormalizable quantization of $T(\iota;F,S)$ is not a single theory. It is a family of theories that depend on parameters. In this section we describe the origin of the parameters in the general case and count them in one example.

\subsection{The origin of the parameters}

The parameters appear in five places.
\begin{enumerate}
\item \emph{The embedding.} By Theorem~\ref{thm:list} an embedding is determined, up to the identifications of Section~\ref{sec:conv}, by its class and by the numbers $n,m,b_i,s$. For $s=0$ these numbers are integers, and the number of independent ones is $3,2,2,1,1,1,1$ in the families 1--7. In general they are rational numbers restricted by \eqref{parity}. These parameters are discrete. They are the charges of the abelian factor, that is, the hypercharges of the components of $\J$. There are no continuous parameters, because a homomorphism of a compact group has no continuous deformations up to conjugation.

\item \emph{The spaces $F$ and $S$.} Write $\J=\bigoplus_\rho\rho\otimes\CC^{m_\rho}$, where $\rho$ runs over the irreducible representations of $G$ that occur in $\J$ and $m_\rho$ is the multiplicity. A $G$-invariant complex subspace has the form $F=\bigoplus_\rho\rho\otimes E_\rho$ with arbitrary subspaces $E_\rho\subset\CC^{m_\rho}$. If all multiplicities are equal to one, the choice of $F$ is the choice of a set of components, which is discrete. If $m_\rho>1$, the subspace $E_\rho$ depends on continuous parameters. The same is true for the real subspace $S$. The number of generations is one more discrete parameter.

An element of the structure group that commutes with $\iota(G)$ transforms a pair $(F,S)$ into a pair that gives the same theory. Moreover, the continuous parameters of $F$ and $S$ do not change the fields and their gauge interactions. They enter the action only through the restriction of the cubic form $N$ to $F\times F\times S$, that is, through the Yukawa couplings.

\item \emph{The Yukawa couplings and the potential.} In $\mathcal Y$ every $G$-invariant component of $N(\psi,\psi,\phi)$ has an independent complex coefficient; for $r$ generations it is an $r\times r$ matrix. The potential $V_4$ is an arbitrary invariant quartic form on $S$. Because the coefficients in $\mathcal Y$ are independent, the continuous parameters of $F$ and $S$ can be absorbed in them. They give no new parameters of the theory; they determine only which components of $N$ are different from zero. Linear changes of the fields that preserve the kinetic terms and commute with $G$ (for example, unitary transformations of the generations) transform the coefficients. Only the orbits of these transformations are parameters of the theory.

\item \emph{The action of the gauge field.} There is one constant for each of the three factors of $G$: these are $g_3$, $g_2$ and $g_Y$. Topological terms do not affect the classical field equations and are not counted.

\item \emph{Quantization.} A renormalizable quantization requires a choice of the set $A$ of added fermions. This choice is discrete, and in general it is not unique. The quantized theory contains all gauge-invariant terms of dimension at most four, with arbitrary coefficients. Among the terms of dimension four there can be terms that are absent from $T(\iota;F,S)$: the kinetic terms and the couplings of the added fermions, and Yukawa couplings that are not components of the cubic form. The terms of dimension less than four are always new, because their coefficients have a dimension and such terms are absent from every conformal theory. These are the invariant linear, quadratic and cubic forms of the scalars and the invariant mass terms of the fermions. If $S\ne0$, there is at least one such term, because $|\phi|^2$ is invariant. So in a theory with scalars quantization introduces at least one new parameter, and this parameter has a dimension.
\end{enumerate}
The scale at which the parameters are defined is not an additional parameter: a change of the scale is compensated by a change of the other parameters \cite{II}.

\subsection{An example}\label{sec:example}

Consider the embedding $\iota_0$ and the spaces $F$, $S$ of Theorem~\ref{thm:main}, with three generations.

\emph{The embedding.} It belongs to family 1 with $s=0$, $n=1$ and $b=(2,2,-4)$. These integers determine the hypercharges \eqref{family}. There are no continuous parameters.

\emph{The spaces $F$ and $S$.} Under $\iota_0(G)$
\begin{equation}\label{decomp0}
\J=(3,2)_1+(3,1)_{-2}+2\,(\tb,1)_2+(\tb,1)_{-4}+2\,(1,2)_{-3}+(1,2)_3+2\,(1,1)_0+(1,1)_6 .
\end{equation}
Three representations have multiplicity two, because $b_1=b_2$. In \eqref{place} they occupy the first two columns of $Y$ and the first two rows of $Z$. So each of the fields $d^c$, $L$, $\Ht$ and $\nu^c$ corresponds to a line in a two-dimensional space: in $\CC^2$ for $d^c$ and in the dual space for the other three fields. In \eqref{place} definite lines are chosen. Let the vectors $d$, $l$, $h$, $\nu$ span these lines; $\langle h,d\rangle$ denotes the pairing and $l\wedge h$ the determinant. Then the components of the cubic form on $F\times F\times S$ are, up to numerical factors,
\begin{equation}\label{angles}
Qu^cH,\qquad\langle h,d\rangle\,Qd^c\Ht,\qquad(l\wedge h)\,Le^c\Ht,\qquad(l\wedge\nu)\,L\nu^cH .
\end{equation}
The subgroup $\U(2)$ of the third factor of $\SU(3)^3$ commutes with $\iota_0(G)$ and acts on $\CC^2$. So only the mutual position of the four lines is essential. It is described by $4\cdot2-3=5$ real numbers ($3$ numbers without $\nu^c$). By \eqref{angles} these numbers are absorbed in the Yukawa couplings, if the three factors in \eqref{angles} do not vanish. For the choice \eqref{place} the factors are equal to $\pm1$.

\emph{The Yukawa couplings and the potential.} The matrices $Y_u,Y_d,Y_e$ contain $54$ real numbers. Unitary transformations of the generations reduce them to $13$ parameters \cite{II}. With $\nu^c$ there is also the matrix $Y_\nu$, and the number of parameters is $20$. The potential is $\lambda(H^\dagger H)^2$, with one parameter.

\emph{The action of the gauge field.} There are three parameters $g_3,g_2,g_Y$.

\emph{Quantization.} The fermions are anomaly-free, so $A$ is empty and there is no choice. The only gauge-invariant terms of dimension at most four that are absent from the classical theory are $H^\dagger H$ with a real coefficient $t$ and, with $\nu^c$, the term $\nu^cM\nu^c$ with a complex symmetric matrix $M$, which gives $11$ more parameters \cite{II}.

The result is the following.
\begin{center}
\small
\begin{tabular}{@{}llcc@{}}
\toprule
Origin & In the example & Without $\nu^c$ & With $\nu^c$\\
\midrule
Embedding & family 1, $n=1$, $b=(2,2,-4)$, $s=0$ & $0$ & $0$\\
Spaces $F$, $S$ & position of the lines of $d^c$, $L$, $\Ht$, $\nu^c$ & $(3)$ & $(5)$\\
Yukawa couplings & $Y_u$, $Y_d$, $Y_e$, $Y_\nu$ & $13$ & $20$\\
Potential & $\lambda$ & $1$ & $1$\\
Action of the gauge field & $g_3$, $g_2$, $g_Y$ & $3$ & $3$\\
\midrule
Classical theory $T(\iota_0;F,S)$ & & $17$ & $24$\\
Quantization & $t$, $M$ & $1$ & $12$\\
\midrule
Quantized theory & & $18$ & $36$\\
\bottomrule
\end{tabular}
\end{center}
The numbers in parentheses are absorbed in the Yukawa couplings and are not included in the sums. If $M=0$, the last column gives $24+1=25$. The last line contains the usual numbers of parameters of the Standard Model and of the Standard Model with massive neutrinos; the angle $\bar\theta$ of the strong interaction is not included.

So in this example the classical conformal theory contains all parameters of the Standard Model except one, and quantization adds the parameter $t$ (and the matrix $M$, if $\nu^c$ is present).

For other embeddings the same parameters can be distributed in another way. For example, in the entry 1b of the table after Theorem~\ref{thm:which} only the Yukawa couplings of the down quarks are components of the cubic form. The fermions $u^c$, $e^c$ and the matrices $Y_u$, $Y_e$ appear there in quantization, together with $t$.

\section{What is assumed, and relation to earlier work}\label{sec:assume}

\textbf{Inputs.} The following are not derived from the Albert algebra.
\begin{itemize}
\item The choice of $F$ and $S$. The other components of $\J$ are discarded.
\item The number of generations.
\item The assignment of all fermions to left-handed fields.
\item Independent coefficients for the components of the cubic form. They are allowed because only $G$ is gauged, not $E_6$. Without this freedom all Yukawa matrices would be proportional to one symmetric matrix, and there would be no quark mixing.
\end{itemize}

\textbf{Earlier work.} Dubois-Violette and Todorov \cite{DV,TDV,DVT} obtained the Standard Model group from subgroups of $F_4$, using the real Albert algebra. A different characterization of this subgroup was given by Baez and Schwahn \cite{BS}. This is our entry 2a. Boyle \cite{Boyle} related one generation to the tangent space of the complex octonionic projective plane, and Baez, Bokor and Boyle \cite{BB} obtained the same
representation from a Jordan triple. These correspond to entry 1a with $\nu^c$. In $E_6$ unification \cite{GRS} the whole group $E_6$ is gauged. Here only $\SU(3)\times\U(2)$ is gauged. What we add to these papers is the field theory: the classical action, its conformal invariance, and its quantization.

\section{Conformal field theories in ten dimensions}\label{sec:ten}

The construction of Section~\ref{sec:cft} can be repeated in ten dimensions. The result is simpler than in four dimensions: conformal invariance leaves no freedom in the action.

\subsection{Spinors and weights}

Let $V=\RR^{9,1}$ be ten-dimensional Minkowski space with coordinates $x^M$, $M=0,\dots,9$, and let $\Gamma^M$ be the gamma matrices. The Weyl spinors of $\Spin(9,1)$ form two spaces $S^+$ and $S^-$ of complex dimension $16$. We use three facts.
\begin{itemize}
\item Majorana--Weyl spinors exist: $S^+$ and $S^-$ are complexifications of real representations. So the complex conjugate of a spinor in $S^+$ is again in $S^+$. (In four dimensions conjugation exchanges the two chiralities.)
\item As representations of $\Spin(9,1)$, with $V$ complexified,
\begin{equation}\label{SS}
S^+\otimes S^+=V\oplus\Lambda^3V\oplus\Lambda^5_+V,\qquad S^+\otimes S^-=\CC\oplus\Lambda^2V\oplus\Lambda^4V .
\end{equation}
The dimensions are $10+120+126$ and $1+45+210$. In particular $S^+\otimes S^+$ contains no invariant.
\item Under $g\to e^{2\sigma}g$ in dimension $d$ a scalar has weight $-\frac{d-2}2$ and a spinor has weight $-\frac{d-1}2$. For $d=10$ these are $-4$ and $-\frac92$. A connection is not changed.
\end{itemize}

\subsection{The theory \texorpdfstring{$T_{10}$}{T10}}

\begin{definition}\label{def:ten}
Let $\iota$ be an embedding, $F\subset\J$ a $G$-invariant complex subspace and $S\subset\J$ a $G$-invariant real subspace. The theory $T_{10}(\iota;F,S)$ is defined on ten-dimensional space-time. Its fields are a gauge field $A$ with the group $G$, a Weyl spinor $\psi$ of positive chirality with values in $F$, and a scalar $\phi$ with values in $S$. The action is
\begin{equation}\label{action10}
S_{10}=\int d^{10}x\,\Big[\,i\bar\psi\,\Gamma^MD_M\psi+\tfrac12|D_M\phi|^2\Big],\qquad D_M=\partial_M-iA_M ,
\end{equation}
where $A_M$ acts on $\J$ by means of $\iota$.
\end{definition}

The gauge field enters only through the covariant derivative. There is no term that contains the gauge field alone, and there are no coupling constants: a constant in front of $A_M$ can be absorbed in $A_M$.

\begin{theorem}\label{thm:ten}
For every embedding $\iota$ and every choice of $F$ and $S$, the theory $T_{10}(\iota;F,S)$ is a classical conformal field theory in ten dimensions. Its action is invariant under conformal transformations of $\RR^{9,1}$, where $A$ is transformed as a $1$-form.
\end{theorem}
\begin{proof}
The proof repeats that of Theorem~\ref{thm:cft}. On a ten-dimensional space with metric $g$ add the term $\frac19R|\phi|^2$, with the sign for which the scalar operator is the conformal Laplacian $P_g=-D^2+\frac29R$ (in Euclidean conventions). Under $g\to\hat g=e^{2\sigma}g$ let the connection be fixed, $\phi\to e^{-4\sigma}\phi$ and $\psi\to e^{-9\sigma/2}\psi$. Then
\[
P_{\hat g}(e^{-4\sigma}\phi)=e^{-6\sigma}P_g\phi,\qquad \slashed D_{\hat g}(e^{-9\sigma/2}\psi)=e^{-11\sigma/2}\slashed D_g\psi .
\]
So both terms of \eqref{action10} acquire the factor $e^{-10\sigma}$, which cancels the factor of the volume element. A conformal transformation of flat space is a diffeomorphism followed by such a rescaling that restores the metric.
\end{proof}

Notice that we do not claim that this proposition describes all conformal theories that can be obtained from Albert algebra in 10D.

\begin{proposition}\label{prop:rigid}
In ten dimensions the following terms are not compatible with conformal invariance.
\begin{enumerate}
\item \emph{Yukawa couplings and mass terms.} For spinors of positive chirality there is no Lorentz-invariant expression that is bilinear in $\psi$ and $\bar\psi$ and contains no derivatives. If spinors of both chiralities are present, such expressions exist, but a Yukawa coupling has dimension $\frac92+\frac92+4=13$ instead of $10$.
\item \emph{The Yang--Mills term.} The density $F_{MN}F^{MN}$ has dimension $4$. So its coefficient $1/g_{10}^2$ has the dimension $(\text{mass})^6$.
\item \emph{A polynomial potential.} An invariant function $V(\phi)$ gives a conformally invariant term only if it is homogeneous of degree $\frac52$. Such a function is not a polynomial.
\end{enumerate}
\end{proposition}
\begin{proof}
The first statement follows from \eqref{SS} and from the fact that the conjugate of $\psi$ belongs to $S^+$. The other statements follow from the weights: a term in the Lagrangian must have dimension $10$, and $\phi$ has dimension $4$.
\end{proof}

So in ten dimensions the embedding $\iota$ and the spaces $F$, $S$ determine the conformal theory completely. The cubic form $N$ and the constants $g_i$, which enter the four-dimensional theory $T(\iota;F,S)$, do not enter $T_{10}(\iota;F,S)$.

\begin{remark}\label{rem:gauge}
Since the action contains no term with the gauge field alone, $T_{10}$ can be considered as the conformal theory of the fields $\psi$ and $\phi$ in an external gauge field. A conformally invariant action that is quadratic in the curvature of $A$ would contain six derivatives. We do not use it. After reduction to four dimensions the gauge field becomes dynamical (Section~\ref{sec:red}).
\end{remark}

\begin{remark}\label{rem:why}
Definition~\ref{def:ten} and Theorem~\ref{thm:ten} can be repeated in any dimension $d$, with the weights $-\frac{d-2}2$ and $-\frac{d-1}2$. Dimension ten is distinguished by its relation to the Albert algebra. The real Albert algebra $H_3(\OO)$ contains the space $H_2(\OO)$ of Hermitian $2\times2$ matrices, which is $\RR^{9,1}$ with the determinant as the quadratic form. The structure group of $H_3(\OO)$ contains a subgroup $\Spin(9,1)$ that preserves this subspace, and
\[
H_3(\OO)=\RR\oplus\RR^{9,1}\oplus S_{\RR},\qquad 27=1+10+16 ,
\]
where $S_{\RR}$ is the space of Majorana--Weyl spinors \cite{Baez}. On an element $(r,v,\theta)$ the cubic form is $N=r\det v-(\theta,\tilde v\,\theta)$ with $\tilde v=\operatorname{tr}v-v$. Its second term is the pairing $S\otimes S\to V$ of \eqref{SS}, that is, it is given by the gamma matrices of ten-dimensional space. In the present paper the structure group acts on the values of the fields and not on space-time, so this relation is not used below.
\end{remark}

\section{Dimensional reduction}\label{sec:red}

\subsection{Fields that do not depend on six coordinates}

Write $x^M=(x^\mu,y^a)$ with $\mu=0,\dots,3$ and $a=1,\dots,6$, and consider fields that do not depend on $y$. The Lorentz group is reduced to $\Spin(3,1)\times\Spin(6)=SL(2,\CC)\times\SU(4)$, and
\begin{equation}\label{branch}
V=(2,2;1)\oplus(1,1;6),\qquad S^+=(2,1;4)\oplus(1,2;\bar4).
\end{equation}
Here $(2,1)$ and $(1,2)$ are the left-handed and the right-handed spinors in four dimensions, and $6=\Lambda^24$ is the vector representation of $\Spin(6)$. The fields of $T_{10}$ give the following fields in four dimensions.
\begin{itemize}
\item The gauge field $A_M$ gives a gauge field $A_\mu$ and six scalars $\Phi_a=A_a$ with values in the Lie algebra $\g$ of $G$. We write them also as an antisymmetric matrix $\Phi_{AB}$, $A,B=1,\dots,4$.
\item The spinor $\psi$ gives four left-handed fermions $\chi^A$ with values in $F$ and four right-handed fermions with values in $F$. The conjugates of the latter are left-handed fermions $\xi^A$ with values in the conjugate representation $\bar F$. Both $\chi^A$ and $\xi^A$ transform in the representation $4$ of $\SU(4)$.
\item The scalar $\phi$ remains a scalar.
\end{itemize}

\begin{proposition}\label{prop:red}
For fields that do not depend on $y$ the action \eqref{action10} is equal to $\int d^6y$ times
\begin{equation}\label{action4}
\int d^4x\,\Big[\,i\bar\chi_A\bar\sigma^\mu D_\mu\chi^A+i\bar\xi_A\bar\sigma^\mu D_\mu\xi^A-\big(\langle\xi^A,\Phi_{AB}\,\chi^B\rangle+\mathrm{h.c.}\big)+\tfrac12|D_\mu\phi|^2-\tfrac12\sum_a|\Phi_a\phi|^2\Big],
\end{equation}
up to phase conventions. Here $\Phi_a$ acts on $\J$ by means of $\iota$, the bracket is the pairing of $\bar F$ and $F$, and the spinor indices are contracted as in the Yukawa terms of \eqref{action}.
\end{proposition}
\begin{proof}
For such fields $D_a=-i\Phi_a$. The terms with $M=\mu$ give the kinetic terms. By \eqref{branch} the component $(1,1;6)$ of $V$ in $S^+\otimes S^+$ comes from $(2,1;4)\otimes(2,1;4)$ and from $(1,2;\bar4)\otimes(1,2;\bar4)$. So the terms with $M=a$ in $\bar\psi\,\Gamma^MD_M\psi$ pair $\xi$ with $\chi$, and their conjugates. With the signature $(+,-,\dots,-)$ the terms with $M=a$ in $\frac12|D_M\phi|^2$ give $-\frac12\sum_a|\Phi_a\phi|^2$.
\end{proof}

We can assume that $y$ runs over a torus of finite volume. After the change of variables $\psi\to(\int d^6y)^{-1/2}\psi$, $\phi\to(\int d^6y)^{-1/2}\phi$ the factor $\int d^6y$ disappears. This changes the dimensions of $\phi$ and $\psi$ from $4$ and $\frac92$ to $1$ and $\frac32$, as it should be in four dimensions. The factor disappears because the action \eqref{action10} is quadratic in $\psi$ and $\phi$.

\begin{theorem}\label{thm:red}
The dimensional reduction \eqref{action4} of $T_{10}(\iota;F,S)$ is a classical conformal field theory in four dimensions with gauge group $G$. Its fermions are left-handed with values in $(F\oplus\bar F)\otimes\CC^4$, and its scalars take values in $S$ and in $\g\otimes\RR^6$.
\end{theorem}
\begin{proof}
In four dimensions $\chi$ and $\xi$ have dimension $\frac32$, and $\phi$, $\Phi_a$, $A_\mu$ have dimension $1$. So all terms of \eqref{action4} have dimension four: they are kinetic terms, Yukawa couplings and a quartic potential. The argument of Theorem~\ref{thm:cft} applies, with the weight $-1$ for $\Phi_a$. (The term with the curvature used in that argument is the four-dimensional one, $\frac1{12}R|\phi|^2$. It is not the reduction of the ten-dimensional term $\frac19R|\phi|^2$, but both vanish in flat space.)
\end{proof}

\subsection{The gauge field}

In \eqref{action4} the fields $A_\mu$ and $\Phi_a$ have no kinetic terms. In four dimensions such terms are compatible with conformal invariance. They are obtained by reduction of the Yang--Mills term: for fields that do not depend on $y$,
\begin{equation}\label{YMred}
\begin{aligned}
&-\sum_i\frac1{4g_{10,i}^2}\int d^{10}x\,F_{i,MN}F_i^{MN}\\
&\qquad=-\sum_i\frac1{4g_i^2}\int d^4x\,\Big[F_{i,\mu\nu}F_i^{\mu\nu}-2\,D_\mu\Phi_{i,a}D^\mu\Phi_{i,a}+\sum_{a,b}\big|[\Phi_{i,a},\Phi_{i,b}]\big|^2\Big].
\end{aligned}
\end{equation}
Here $i$ labels the three factors of $G$, the index $a$ is summed, and $g_i^2=g_{10,i}^2/\!\int d^6y$. By Proposition~\ref{prop:rigid} the left-hand side is not conformally invariant in ten dimensions: $g_{10,i}^2$ has the dimension $(\text{length})^6$. The constants $g_i$ are dimensionless, and the right-hand side is conformally invariant in four dimensions. So the reduction of $T_{10}$ together with the Yang--Mills term is a four-dimensional CFT with dynamical gauge fields. In ten dimensions the conformal invariance of this theory is violated only by the constants $g_{10,i}$.

\subsection{Chiral reduction and generations}

The fermions of \eqref{action4} form the representation $(F\oplus\bar F)\otimes\CC^4$ of $G$, which is real. So this theory is not chiral, for every $F$. This is a general property of reduction on a flat space \cite{Witten}. To obtain the chiral theories of Section~\ref{sec:cft} we use a symmetry of $T_{10}$ and keep only the invariant fields, as in \cite{FM}.

The theory $T_{10}$ is invariant under the rotations of the coordinates $y$, which form the group $\Spin(6)=\SU(4)$, and under the group $\U(1)_\psi$ of transformations $\psi\to e^{i\theta}\psi$. Let $\Gamma$ be a subgroup of $\SU(4)\times\U(1)_\psi$. The fields that do not depend on $y$ and are invariant under $\Gamma$ form a classical field theory in four dimensions. Its action is the restriction of \eqref{action4}, and its solutions are solutions of the full theory. It is conformal by Theorem~\ref{thm:red}.

Identify $\RR^6$ with $\CC^3$ and take
\begin{equation}\label{Gamma}
\Gamma=\Big\{\big(\operatorname{diag}(e^{i\alpha},e^{i\alpha},e^{i\alpha},e^{-3i\alpha}),\ e^{-i\alpha}\big)\Big\}\subset\SU(4)\times\U(1)_\psi .
\end{equation}
The first component acts on $\CC^3$ as multiplication by a scalar of absolute value one.

\begin{theorem}\label{thm:chiral}
The fields of $T_{10}(\iota;F,S)$ that do not depend on $y$ and are invariant under the group \eqref{Gamma} are the gauge field $A_\mu$, the scalar $\phi$ and three left-handed fermions $\chi^1,\chi^2,\chi^3$ with values in $F$. The reduced action is
\begin{equation}\label{action3}
\int d^4x\,\Big[\,i\sum_{A=1}^3\bar\chi_A\bar\sigma^\mu D_\mu\chi^A+\tfrac12|D_\mu\phi|^2\Big].
\end{equation}
Together with the Yang--Mills term \eqref{YMred} it is the theory $T(\iota;F\otimes\CC^3,S)$ of Definition~\ref{def:cft} with $\mathcal Y=0$ and $V_4=0$.
\end{theorem}
\begin{proof}
An element of $\Gamma$ multiplies $\chi^A$ by $e^{i\alpha}e^{-i\alpha}=1$ for $A\le3$ and by $e^{-4i\alpha}$ for $A=4$. The right-handed fermions transform in the representation $\bar4$. They are multiplied by $e^{-2i\alpha}$ for $A\le3$ and by $e^{2i\alpha}$ for $A=4$. The scalars $\Phi_{AB}$ are multiplied by $e^{2i\alpha}$ or by $e^{-2i\alpha}$. The fields $A_\mu$ and $\phi$ are invariant. It remains to set the fields that are not invariant equal to zero in \eqref{action4} and \eqref{YMred}.
\end{proof}

\begin{remark}\label{rem:gen}
The three copies of $F$ are three generations in the sense of Section~\ref{sec:cft}. They form the representation $3$ of the group $\SU(3)\subset\SU(4)$ of the rotations of $\CC^3$ that commute with $\Gamma$. So the number three appears here as the complex dimension of $\RR^6=\CC^3$. But it depends on the choice of $\Gamma$. If $\Gamma$ is generated by the element $(i\cdot1,\,-i)$, where $i\cdot1$ is a generator of the center of $\SU(4)$, the same argument gives four generations. The number of generations obtained in this way is at most four, and it remains an input, as in Section~\ref{sec:assume}.
\end{remark}

\subsection{Relation to the Standard Model}

By Proposition~\ref{prop:rigid} the Yukawa couplings $\mathcal Y$ and the potential $V_4$ cannot be obtained from a conformal theory in ten dimensions. In four dimensions they are compatible with conformal invariance, and by Definition~\ref{def:min} they are added in quantization, together with all other gauge-invariant terms of dimension at most four.

\begin{corollary}\label{cor:ten}
Let $\iota_0$ and $S$ be as in Theorem~\ref{thm:main}, and let $F_0$ consist of one copy of $Q,u^c,d^c,L,e^c$. In every minimal renormalizable quantization of the reduction of $T_{10}(\iota_0;F_0,S)$ described in Theorem~\ref{thm:chiral} no fields are added, and the quantized theory is the Standard Model. If $F_0$ contains also $\nu^c$, it is the Standard Model with massive neutrinos.
\end{corollary}
\begin{proof}
The reduced theory has the fields of Theorem~\ref{thm:main}, with three generations. Its fermions are anomaly-free, so no fields are added. The gauge-invariant terms of dimension at most four are listed in the proof of Theorem~\ref{thm:main}: the gauge and kinetic terms, the Yukawa couplings \eqref{channels}, $(H^\dagger H)^2$, $H^\dagger H$ and, with $\nu^c$, the term $\nu^c\nu^c$.
\end{proof}

Thus the Standard Model is a minimal renormalizable quantization of a four-dimensional CFT that is obtained by reduction from a ten-dimensional conformal theory. The parameters are distributed here in another way than in Section~\ref{sec:example}. The ten-dimensional theory has no continuous parameters. The constants $g_i$ appear in the reduction of the Yang--Mills term. The other $15$ of the $18$ parameters of the Standard Model, namely the Yukawa couplings, $\lambda$ and $t$, appear in quantization. By Theorem~\ref{thm:main} the Yukawa couplings are components of the cubic form, but the ten-dimensional theory does not use the cubic form.

\begin{remark}\label{rem:e7}
Without the condition of invariance under $\Gamma$ the reduced action \eqref{action4} contains Yukawa couplings: the scalars $\Phi_a$ in these couplings come from the gauge field. Yukawa couplings with scalars that take values in $\J$ could arise in the same way if the gauge group in ten dimensions were larger than $G$. For example, $\mathfrak e_7=\J\oplus(\mathfrak e_6\oplus\CC)\oplus\J^*$, and the action of $\J\subset\mathfrak e_7$ on the representation of dimension $56$, which contains $\J\oplus\J^*$, is given by the cubic form $N$ (this is Freudenthal's construction of $\mathfrak e_7$; see \cite{Baez}). We do not study this possibility here.
\end{remark}
{\bf Acknowledgments}

This paper was written by AI (Claude, ChatGPT). The AI answered my questions and confirmed my conjectures. In particular, I introduced the notion of minimal
 renormalizable quantization of classical CFT and conjectured that this procedure leads to the Standard Model.

\end{document}